\documentclass[fleqn,usenatbib]{mnras}

\usepackage{newtxtext,newtxmath}

\usepackage[T1]{fontenc}

\DeclareRobustCommand{\VAN}[3]{#2}
\let\VANthebibliography\thebibliography
\def\thebibliography{\DeclareRobustCommand{\VAN}[3]{##3}\VANthebibliography}

\usepackage{graphicx}	
\usepackage{amsmath}	

\newcommand{\hb}{H$\beta$}

\newcommand{\mgii}{Mg~{\sc ii}}
\newcommand{\feii}{Fe~{\sc ii}}

\newcommand{\Lbol}{L$_{\rm bol}$}
\newcommand{\Lion}{L$_{\rm ion}$}
\newcommand{\MBH}{M$_{\rm BH}$}
\newcommand{\RBLR}{R$_{\rm BLR}$}

\newcommand{\Qion}{Q$_{\rm ion}$}
\newcommand{\Msun}{M$_{\odot}$}

\newcommand{\ergs}{erg~s$^{-1}$}

\newcommand{\LLedd}{L/L$_{\rm Edd}$}
\newcommand{\Luv}{L$_{3000}$}
\newcommand{\Lopt}{L$_{5100}$}

\newcommand{\rhalf}{\ifmmode r_{\rm 1/2} \else $r_{\rm 1/2}$\fi}
\newcommand{\Rg}{\ifmmode R_{\rm g} \else $R_{\rm g}$\fi}
\newcommand{\Mrdot}{\ifmmode \dot{M}\left(r \right) \else $\dot{M}\left(r \right)$\fi}
\newcommand{\Medddot}{\ifmmode \dot{M}_{edd} \else $\dot{M}_{edd}$\fi}
\newcommand{\Moutdot}{\ifmmode \dot{M}_{\rm out} \else $\dot{M}_{\rm out}$\fi}
\newcommand{\Mindot}{\ifmmode \dot{M}_{\rm in} \else $\dot{M}_{\rm in}$\fi}
\newcommand{\Mwinddot}{\ifmmode \dot{M}_{\rm wind} \else $\dot{M}_{\rm wind}$\fi}

\title{Revisiting broad line region size and black hole mass measurements in AGN samples}
\author{Hagai Netzer}

\author[Hagai Netzer]{
Hagai Netzer,$^1$\thanks{E-mail: hagainetzer@gmail.com}
\\
$^{1}$ School of Physics and Astronomy, Tel Aviv University, Tel Aviv 69978, Israel 
}

\date{Accepted XXX. Received YYY; in original form ZZZ}

\begin{document}
\label{firstpage}
\pagerange{\pageref{firstpage}--\pageref{lastpage}}
\maketitle


\begin{abstract}
        Thin accretion disks around supermassive black holes (BHs) are thought to be the powerhouse of most active galactic nuclei (AGN). Given the disk luminosity and the spectral energy distribution (SED), one can derive the characteristic properties of AGN using scaling relationships
        between the disk luminosity at a certain wavelength, the size of the broad line region (BLR), and the width of the emission lines emitted by the gas surrounding the BH.
        In this paper, I discuss the limitations of the scaling relations used for decades to estimate the central BH mass  and show that a BLR size based only on
        $(\lambda L_{\lambda}) ^{\beta}$ leads, in many cases, to erroneous results. This is because the number of ionizing photons emitted by the disk, which underpins such scaling relations, depends on both BH mass and accretion rate and cannot be uniquely determined from monochromatic luminosities like \Lopt\ and \Luv. Adding a second term proportional to $\lambda L_{\lambda} /M_{BH}$ to the BLR size equation significantly changes            \RBLR\ and \MBH. I applied the two-term method to several large AGN samples and found that
         for the adopted thin-disk models with spin parameters of 0.7 or less, the new method yields black hole masses that are systematically smaller than conventional single-term estimates, by up to about 0.6 dex for the most massive AGN.

\end{abstract}





\section{Introduction}

Active galactic nuclei (AGN) are powered by accreting massive black holes (BHs), where, in many cases, the inflowing gas forms an optically thick, geometrically thin accretion disk. Fast luminosity variations, with a typical amplitude of the order of 20-50\%, are common in local AGN with a BH mass (\MBH) of the order of 10$^7$\Msun. The observed variations suggest an unstable accretion flow, yet the time-averaged spectral energy distribution (SED) resembles that of a stable thin disk, except for the most violent variables. This enables a realistic estimate of the luminosity and shape of the ionizing continuum, which is not directly observed even in high-redshift sources. Combining a variable ionizing continuum with variable emission lines from the high-density gas surrounding the disk can yield reliable estimates of BH mass. 

 Of the various methods to measure the mass of active BHs, reverberation mapping (RM) \citep[see detailed reviews in][]{Kaspi2000,Peterson2004,Bentz2013,Lira2018,U2022}, and NIR interferometry \cite[see][and references therein]{GRAVITY2021} are the most accurate. They provide information on the size of the broad-line region, \RBLR, which is the mean emissivity radius of the BLR, and \MBH\ for several hundred sources, mostly at low redshift. However, most of the information on the global population comes from very large AGN samples that use various scaling relationships to estimate \RBLR\ and \MBH.  Unfortunately, such estimates are based on properties  that cannot be observed from the ground, such as the 
 ionizing luminosities
(\Lion), or the  
 total number of ionizing photons with $h\nu > 13.6$ eV emitted per second 
(\Qion). 
This, plus other uncertainties, reduces the precision of \RBLR\  estimates to no better than a factor of 2-3, with even greater uncertainties in \MBH. 

In this paper, I present a new method to improve BLR size and BH mass estimates by adding a new term proportional to \Lopt/\MBH\ to the \RBLR\ equation. 
In Section\,2, I explain the limitations of current methods, and in Section\,3, I present a new two-term method to improve the older estimates. In Section\,4, I apply the new method to several large AGN samples; in Section\,5 I discuss its advantages and limitations; and in Section\,6, I present the conclusions of the paper.

\section{Thin accretion disks and \RBLR\ estimates}
\label{theoretical_and_empirical}

The results of several large RM campaigns on mostly low-redshift AGN, and the observed relative intensity of several broad emission lines in AGN of very different luminosities, suggest that the physical conditions in their BLRs scale with 
 \RBLR$^2$.
This can be achieved when \Qion\ is proportional to \RBLR$^2$, and the particle density ($n_h$) at \RBLR\ is
similar in different sources. Under such conditions, the
ionization parameter,
$U$=\Qion/$4 \pi  R_{BLR}^2 n_h c$, where $c$ is the speed of light, is practically the same in all sources. Since \Qion\ cannot be directly measured, it is usually replaced by $\lambda L_{\lambda}$ at a certain wavelength. The result is a simple scaling relation for the entire AGN population, e.g., 
\begin{equation}
  R_{BLR} = a_0  (\lambda L_{\lambda}) ^\beta \,\,\, .  
  \end{equation}

Hereafter, I use the notation 
\Lopt=$\lambda L_{\lambda}$ at $\lambda =$5100\AA, and
\Luv=$\lambda L_{\lambda}$ at $\lambda =$3000\AA. 
 For \Lopt$ \approx 10^{44}$ erg/s, and $\beta = 0.4- 0.55$, $a_0 = 25-35$ light days (ld)
\citep[see e.g.][and references therein]{Kaspi2000,Bentz2013,DallaBonta2020,Woo2024,Shen2024,McDaugall2026}.
The interpretation is that $\log$\Lopt\ is proportional to $\log$\Lion\ or 
$\log$\Qion.   
Unfortunately, 
{\it this assumption is inconsistent with several known properties of AGN}. For example, if the central ionizing source is a thin accretion disk around a central BH, as  argued in the following and in numerous other publications, 
 $\log$\Qion\ depends on \MBH, BH spin, and BH accretion rate (or \LLedd) and is not linearly proportional to $\log$\Lopt. Moreover, $n_h$ is not necessarily the 
  same in \RBLR\ from different sources, as required to achieve the same ionization parameter.

This paper presents a simple-to-use method to estimate \RBLR\ and \MBH\ in type-I AGN, assuming the gas is ionized by an optically thick geometrically thin accretion disk. The method is based on the following assumptions:

\begin{enumerate}
\item
The optical-UV SED observed in most AGN is produced by a thin accretion disk \cite[see][hereafter SS73]{Shakura1973}. Several publicly available codes have calculated the emitted spectrum of such disks, with or without a hot corona thought to emit the observed X-ray radiation. 
The accretion disk code used in the present calculations is described in \cite{Slone2012} (SN12). It includes full relativistic (NT) corrections and Comptonization in the disk atmosphere. It can also be used to calculate the spectrum emitted in the presence of mass outflow from the disk atmosphere, a scenario which is not considered in the present work. The code does not include additional GR effects such as ray tracing from the disk to the observer. These effects are more important in high-spin BHs because of the strong gravity very close to the BH.
Two limb-darkening laws are commonly used in the calculations. The first is a simple angular dependence, 
$\nu L_\nu (i) \propto \cos(i)$, where $\nu L_{\nu}(i)$ is the monochromatic luminosity emitted at angle $i$ relative to the rotational axis of the disk.  
The second takes into account scattering in the disk atmosphere,
and is given by $\nu L_\nu (i) \propto \cos i(1+2\cos i)$. In the calculations presented here, I use only the first law. In this case, $L_{\nu}(i=0^\circ)$, integrated over all frequencies, is twice the disk's bolometric luminosity, \Lbol.

\item
The calculations apply to three spin parameters with three different mass-to-luminosity conversion efficiencies, $\eta$: $a=0$ ($\eta=0.057$), $a=0.7$ ($\eta=0.104$), and $a=0.998$ ($\eta=0.321$). 
Regarding the Eddington ratio, 
it is observationally established that \RBLR\ in fast-accreting AGN with 
\LLedd$ > 0.5\text{--}1$, is smaller by a factor of 2--3 compared with the canonical RM approximation \citep[e.g.][and references therein]{Du2018}. A likely explanation is that, at such a high accretion rate, the disk becomes slim, and most of the BLR emission originates near the disk's equatorial plane, where shadowing by the slim disk dramatically reduces \Qion/\RBLR$^2$. In this paper, I address only thin accretion disks, since current slim-disk calculations are highly uncertain \citep[see e.g.][]{Lasota2016,Czerny2019}. It is unclear how reliable thin-disk models are at high \LLedd. I therefore experimented with two possible ranges of \LLedd: $\text{0.01--0.8}$ and  $\text{0.01--0.4}$

\item
The X-ray radiation is assumed to result from scattering of UV photons with $h\nu > 13.6$ eV by a hot corona. Such disks are referred to as 'optical-X-ray disks'. I assume that the corona is much smaller than the disk and does not affect the location of the innermost stable circular orbit (ISCO). Given this assumption, the ionizing luminosity, \Lion, is identical to that of a disk without a corona, although \Qion\ depends on the corona properties because a small number of hard X-ray photons can carry the same amount of energy as a larger number of soft X-ray photons.

\item
\RBLR\ is defined as the mean-emissivity radius of the hydrogen Balmer lines. Observations show (see the Black Hole Mass Database archive; \citep[see][]{Bentz2015}) that in several well-studied cases, $R({\rm H}\alpha) > R({\rm H}\beta) > R({\rm H}\gamma)$. 
In this paper, I assume \RBLR=$R({\rm H}\beta)$. I also assume that the mean emissivity radii of \hb\ and \mgii\ are identical; an observational issue addressed by numerous publications \citep[e.g.,][hereafter TN12]{Trakhtenbrot2012} and discussed further in Section\,4. There are indications that the calculated and observed L$({\rm H}\beta)$ differ by 30--50 percent \citep[e.g.,][and references therein]{Netzer2025}, depending on the photoionization scheme used to model the BLR. In this paper, I focus on the observations and avoid extensive theoretical calculations. 

 \item 
 The constant density and ionization parameter can only be obtained from detailed photoionization calculations. There
 are three generic types of such calculations: The LOC model \citep[][]{Baldwin1995}, the external pressure-confined cloud models \citep[][]{Rees1989,Kaspi1999}, 
and the radiation-pressure-confined (RPC) cloud model  
\cite[][]{Baskin2014,Netzer2020}. Of these three, only the RPC model yields a constant ionization parameter at the hydrogen ionization front within the clouds. In such a model, $U$ is the same in all objects at all BLR locations where the ionizing photon flux, \Qion/\RBLR$^2$, 
is the same. For this reason only, I choose the RPC model to represent the conditions in the BLR. None of the results presented below depend on this assumption.
 \end{enumerate}

To summarize, a fundamental problem in finding \Qion, or the ionizing luminosity of thin accretion disks, is that a single-term dependence between these quantities and the disk's monochromatic luminosity at a specific wavelength is insufficient. This is because both \Qion\ and \Lion\ depend on BH mass and accretion rate and, hence, require a two-parameter fit. Below, I suggest a method to estimate \MBH\ that yields the required \Qion\ and ensures a constant ionization parameter across all BLRs ionized by such disks.

\section{\Qion-based analysis}

\subsection{\RBLR\ \MBH\ and \Qion\ calculations}

The calculated \Qion\ for an accretion disk with known mass and accretion rate, together with the measured $a_0$ from equation 1, allows the normalization of \Qion/\RBLR$^2$ for all AGN. To obtain \Qion,
I used the SN12 code to calculate disk SEDs for BH masses in the range $10^7$--$10^{10}$\Msun, using a large range of mass accretion rates in all cases. A more fundamental issue is the limit on \LLedd\ since beyond a certain value, the disk becomes slim and \Qion, and the SED itself, no longer agree with the thin-disk assumption \citep[see e.g.,][]{Czerny2019}. I therefore tested two possible ranges of \LLedd, 0.01--0.8 and 0.01--0.4 (see details below). I used three values of the BH spin: $a=0$ ($\eta=0.057$), $a=0.7$ ($\eta=0.104$), and $a=0.998$ ($\eta=0.321$). Above the maximum allowed \LLedd, the translation to \Qion\ can differ substantially from the standard thin-disk numbers. The chosen angular dependence ($\cos i$) with no limb darkening implies that $\nu L_{\nu}(i=60^\circ)$ gives the total monochromatic luminosity of the disk. 
I assumed this is the mean bolometric luminosity seen by the gas in the BLR (e.g., a flared disk-like BLR with an opening angle relative to the disk plane of 30--40 degrees). 

\begin{figure} \centering      
\includegraphics[width=0.95\linewidth]{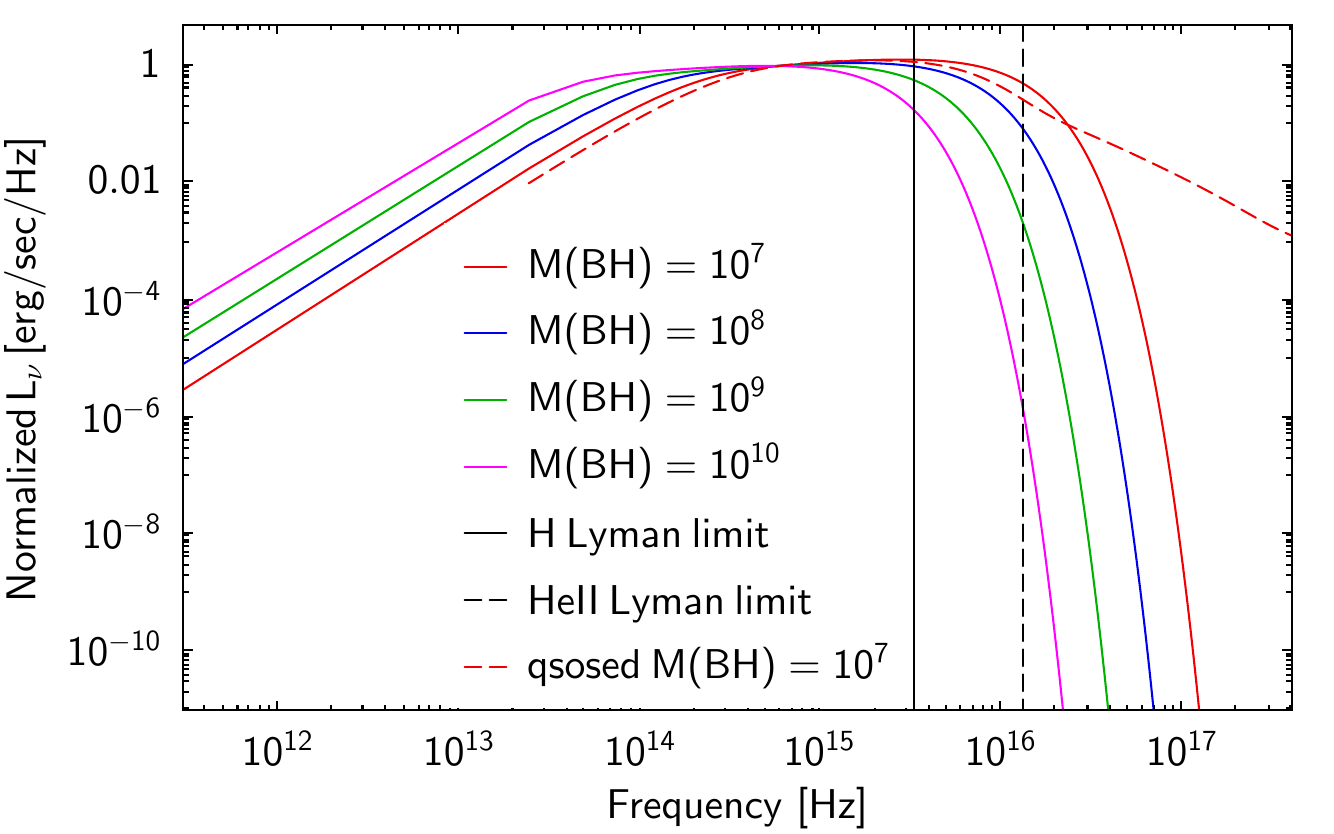}
  \caption{Normalized disk SEDs for several BH masses, $\eta=0.104$ and \LLedd=0.1. None of the models, except for ${\it qsosed}$, includes an X-ray-emitting corona (see text for details).
}
        \label{figure_1}
\end{figure}

Figure~\ref{figure_1} shows several calculated normalized SEDs of optical-UV accretion disks with $\eta=0.104$ and \LLedd=0.1,  illustrating the decreasing ionizing luminosity with increasing \MBH.
The SEDs do not include the X-ray radiation associated with optical-X-ray disks, such as those shown in \cite{Wu2025}. \Qion\ in such systems may differ from the one calculated here for a pure optical disk. To check this possibility, I used the $qsosed$ code in $XSPEC$ to calculate three
spectra of cold disks with a hot corona for \MBH=$10^7$\Msun, \MBH=$10^8$\Msun, and \MBH=$10^9$\Msun, \LLedd=0.1 and $\eta=0.104$. Fig.~\ref{figure_1} shows the first case.

While all the basic parameters, including the inclination to the line of sight (without the limb-darkening factor) can be chosen as input parameters for $qsosed$, the main difference is the assumption that the corona emits 0.02\LLedd\ of the total radiation. For \LLedd=0.1, 20\%\ of the emitted radiation hardly affects the emission line gas. I used the $qsosed$  spectra to calculate \RBLR\ in the same way as for the SN12 models, and found them to be 15-21\%\ smaller. This is consistent with the weaker UV radiation in the $qsosed$ models. The differences are small enough to allow a direct comparison between the \cite{Wu2025} models and those presented in this paper. 

 The thin accretion disk spectra calculated with the SN12 code show that approximately, $\log$\Luv=$\log$\Lopt+0.25. The differences between the two luminosities depend on the slope $\gamma$ in $L_{\nu} \propto \nu^{\gamma}$. For $\gamma=1/3$, the difference is 0.307 dex. This applies to small-mass, high-accretion-rate BHs. For comparison, TN12 measured these two numbers in a very large SDSS sample and found 
 $\log$\Luv-$\log$\Lopt=0.15-0.21. In the present paper, I assume the difference is 0.25 dex and use the two luminosities interchangeably, depending on the sample.

For type-I AGN with random inclinations
to the line-of-sight in the range of 0-60 degrees, the median observed inclination is  $\cos i=0.75$. 
As explained, the normalization of \RBLR\ (the constant $a_0$ in equation 1) is based on RM measurements in low-redshift AGN.
In \cite{Wang2024} (hereafter WW2024), which I take here to represent several recent RM studies, $\beta\approx 0.42$ and $a_0 \approx 25$ ld for \Lopt$=10^{44}$\ergs, regardless of \MBH. Most AGN used to determine $a_0$ contain BHs with a mass close to or below $10^8$\Msun. For the same \Lopt\ and \MBH$=10^8$\Msun, \Qion=$10^{55.3}$ ionizing photons per second and \RBLR(\Qion)=38 ld. These values refer to a 60-degree inclination.
As expected, \RBLR(\Qion) and \RBLR(\Lopt) are not necessarily the same. 
 The constant \Qion/\RBLR$^2$ used throughout this paper was obtained from those values of \MBH, \Lopt,  and \Qion.

Assuming a bound system of BLR clouds moving in circular Keplerian orbits, the \Qion/\RBLR$^2$ normalization, and \ MBH, which is known from the disk model, I obtained ${\rm FWHM}(i=60^\circ)$ from 
\begin{equation}
   M_{BH}=f_{FWHM}  R_{BLR} \times {\rm FWHM}(i=60^\circ)^2 / G\,\, ,
   \label{basic_BH_mass}
\end{equation}
where G is the gravitational constant and  
$f_{FWHM} \approx 1$ is the mass scaling factor for the case where FWHM replaces the line orbital velocity. This value of $f_{\rm FWHM}$ is often used to calculate BH mass in large AGN samples  (see e.g., WW2024, TN12   and \cite{Shen2024}). The associated uncertainty is often quoted as smaller than 20 percent\footnote{I do not address the extensive discussion in the literature about the best scaling factor $f$ which is not directly related to the main point of the paper}.  All mass calculations presented in this paper assume $f_{FWHM} = 1$, and the uncertainty on this parameter is not included in the error budget 
of \MBH. 

There are clear indications of outflow motion in some of the objects observed by GRAVITY \citep[see][]{GRAVITY2026}. The fraction of such sources in the general population is unknown, and large spectroscopic surveys cannot identify these objects. Assuming outward velocity similar to the escape velocity from the BH, the mass differences are of order $\sqrt{2}$. Models involving large turbulent motion that contribute significantly to the line width have also been proposed 
\citep[see][]{Czerny2011}. Such sources cannot be directly identified in large spectroscopic samples and are excluded from the present discussion.

\begin{figure} \centering      
\includegraphics[width=0.95\linewidth]{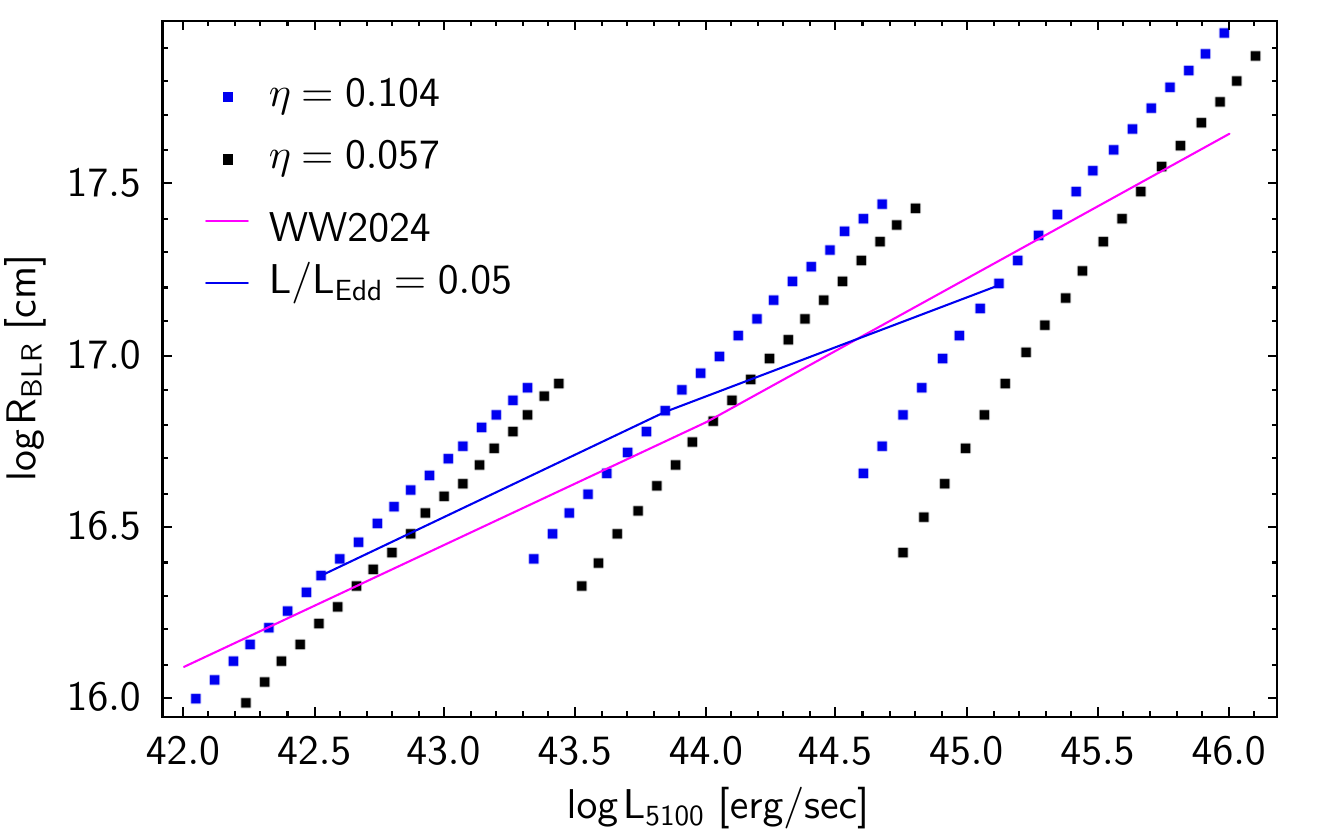}
        \caption{
        $\log$\RBLR\ vs. $\log$\Lopt\ for accretion disk models with a constant 
        $Q({\rm ion})/$\RBLR$^2$. The chosen BH masses, represented by pairs of dotted lines from left to right, are 
        \MBH$=10^7$\Msun, \MBH$=10^8$\Msun, and \MBH$=10^9$\Msun. The two models for each \MBH\ represent two spins: $a=0$,  right line, and $a=0.7$, left line. \LLedd\ increases from 0.01 (bottom) to 0.8 (top). The dotted lines are given roughly by 
        \RBLR$\propto $\Lopt$^{0.7-0.8}$.
        Also shown are the WW2024 best-fit line and a line connecting all points with \LLedd=0.05 in the $a=0.7$ case.
        Note that a specific value of \Lopt\ can represent more than one disk model.
        }
        \label{figure_2_RBLR}
\end{figure}

Figure~\ref{figure_2_RBLR} shows $\log$\RBLR\ as a function of $\log$\Lopt($i=60^\circ)$ for \MBH=$10^7$\Msun, $10^8$\Msun, and $10^9$\Msun,  \LLedd$=0.01\text{--}0.8$, and two spin parameters with $\eta=0.057$ and $\eta=0.104$. Changing the \LLedd\ range to 0.01-0.4 made no significant changes to the results. I also show the WW2024 curve and a broken line connecting points with \LLedd$=0.05$ for models with $\eta=0.104$. 

There are two clear trends in Figure~\ref{figure_2_RBLR}: one for a specific BH mass given roughly by 
\RBLR$\propto $\Lopt$^{0.7-0.8}$ (i.e.,
\Qion$^{0.5} \propto$\Lopt$^{0.7-0.8}$),
and one across the entire range of masses with a much shallower slope. 
The canonical slopes of RM campaigns, $\beta \approx 0.4-0.5$, is a combination of the two
and depends on the mass range and mass distribution in the sample. For example, in the  WW2024 sample,  $\beta=0.42$. 
 As Figure~\ref{figure_2_RBLR} shows, this slope is very close to a broken line connecting all three masses at \LLedd=0.05. This line already combines two power laws with different slopes, and larger \MBH\ will yield a shallower slope in the high-mass region.

\subsection{Single-term fits}
\subsubsection{The uncertainty on \MBH}

To evaluate the expected distribution of BH mass and BLR size based on the single-term method, I ran a two-step process designed to cover the range of possible inclinations, from 0-60 degrees, giving equal weight to equal intervals of $\cos i$, and two ranges of \LLedd, $0.01-0.4$ and $0.01-0.8$. The model includes four mass groups and three spin parameters, 0, 0.7, and 0.998. The  ''observed'' \Lopt$(i)$ is proportional to $\cos i/0.5$ and the observed FWHM$(i)$ is proportional to 
$\sin i/0.866$. 
I then obtained \RBLR\ and \MBH\ from equations 1\&2, assuming $ a_0=25$ lds and $\beta=0.42$, as in WW2024.
Since the median inclination is at $\cos i =0.75$,
the uncertainties are 
$dL_{5100}/L_{5100}=0.33$, which is symmetric around the median, and $d_{\rm FWHM}/{\rm FWHM}=0.45$, which is not symmetric around the median and does not take into account sources with ${\rm FWHM} < 1000$ km/sec
that are normally removed from type-I AGN samples. 

 One realization of the model corresponds to one AGN sample, with a similar number of sources with \MBH=$10^7$\Msun, $10^8$\Msun,
 $10^9$\Msun, and \MBH=$10^{10}$\Msun. \LLedd\ is in the allowed range mentioned above and  the step size in \LLedd\ is a factor of 1.25.
 I iterate over all masses and all values of \LLedd\ and randomly select one inclination per source. The entire simulation includes 50-100 realizations per spin parameter.

\begin{figure} \centering      
\includegraphics[width=0.95\linewidth]{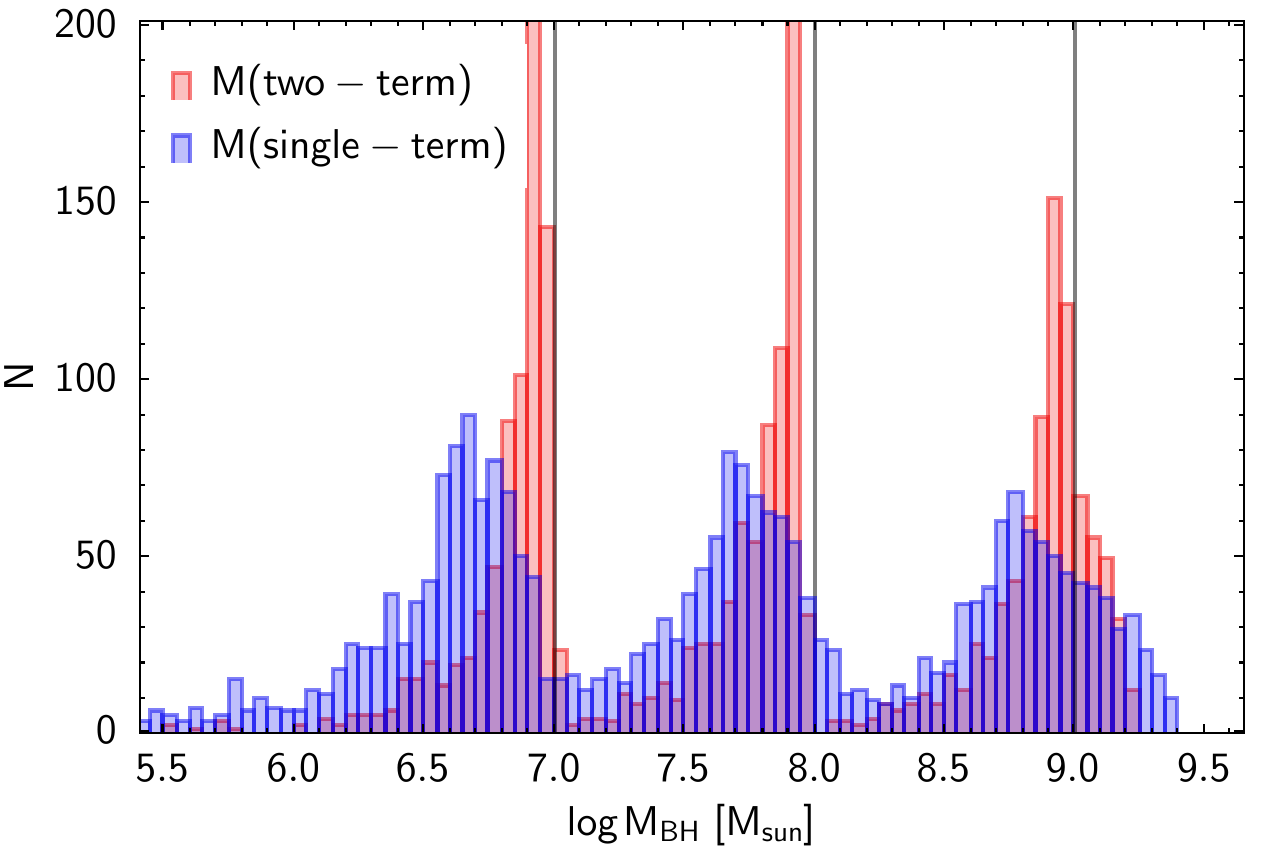}

\caption{BH mass histograms showing the single-term $\log$\MBH\ distributions in blue and the two-term distributions in pink. The vertical black lines indicate the reference BH masses.   Note the significantly wider distribution of the single-term solutions, with a typical width of 0.35 dex.
}
\label{figure_4_MBH}
\end{figure}

 Comparing the model with the simulated \RBLR\ and \MBH\ reveals large uncertainties in equations 1 and 2. The \RBLR\ diagram (not shown here) shows radii that differ substantially from the \RBLR($i=60^\circ$) expected from the model, and the deviation depends strongly on BH mass. As for the  simulated mass distribution, this is shown in  
  Figure~\ref{figure_4_MBH}, which compares the expected (vertical black lines) and simulated (blue histograms) BH masses. 
 The single-term mass histogram is very broad, and many objects deviate substantially from the expected mass. Based on the histogram widths, the typical dispersion is about 0.35 dex.

  \subsubsection{\Lbol\ and \LLedd}

 One way to calculate \Lbol\ is to use the observed continuum flux longward of 5100\AA, at a wavelength where 
 $L_{\nu} \propto \nu^{1/3}$, and use
 equations 4.52 \& 4.53 in \cite{Netzer2013} to derive the mass accretion rate, which, at those wavelengths, depends on the disk inclination and is independent of the spin. This can then be used to obtain \Lbol\ for every inclination and spin. A second way is to combine broadband SED observations and general accretion disk models, and derive bolometric correction factors for various continuum bands \citep[see e.g.,][and references therein]{Netzer2019,Wu2022}. The main uncertainties are the unknown inclination and the BH spin. Assuming random inclinations, this method has an uncertainty of about 0.3-- 0.5 dex, and the combined uncertainty in \LLedd, using the uncertainty in \MBH\ from the single-term method, is about 0.5 dex. 
 
 A recent study by \cite{Risaliti2026} used a different approach to find \Lbol, based on spectral fitting of a large number of SDSS AGN from the \cite{Wu2022} sample with $z =0.8-2.0$ and \Lbol=$10^{44.8}-10^{46.8}$ \ergs. The peak in $\nu L_{\nu}$ in most of these sources is at a rest wavelength shorter than 1600\AA, probably around 1000\AA. The authors suggested ways to estimate \Lbol\ from the measured \Luv\ (eqn. 3 there) and from the measured or estimated peak in $\nu L_{\nu}$. 
 Using this \Lbol, they claimed a very narrow dispersion in the measured \LLedd, which is centered near 
  0.1, almost independent of \Lbol. This suggests very little dispersion in \Lbol, probably a common property of blue AGN in the \cite{Wu2022} SDSS sample. More discussion of these issues, including GR effects like ray tracing in the strong gravitational field of the central BH, is also provided in that paper.

\cite{Risaliti2026} extended their calculations to 
 the observed luminosity of several strong emission lines (the `Baldwin Effect'), which seems to support the connection between \Lbol\ and  L$\nu$ derived from their equation 3.
 
 Much of the discussion in \cite{Risaliti2026} is not directly related to the present paper, which claims that \LLedd\ increases with \Lbol. I discuss this only in the appendix. An exception is the similarity between their equation\,3 and equation\,4.53 in \cite{Netzer2013}. However, their equation\,3 omits the accretion efficiency, $\eta$, and the inclination, $\cos i$. The inclination is almost impossible to obtain from direct observations, and $\eta$, which is related to the maximum disk temperature and hence to the maximum in $\nu L_{\nu} $, is hard to measure in most objects in that sample.

 As shown below, the new two-term method presented in this paper yields smaller \MBH\ for all masses above about $10^{8.5}$\Msun\ and an asymmetric \LLedd\ distribution. I explain the method in the next section and revisit this issue in an appendix.

\subsection{Two-term fits}

Figure~\ref{figure_2_RBLR} suggests that the use of \Lopt\ to recover the intrinsic R-L relationship requires two terms: one 
which increases slowly with \MBH, and one which rises steeply and depends on \Lopt/\MBH, i.e. \LLedd.  
The idea was proposed in \cite{Netzer2010} (hereafter NM2010), in relation to acceleration of magnetically confined clouds by radiation-pressure force in large Eddington ratio sources, and later discussed in  \citep[][]{Mejia2018a}

The two-term approach assumes that \RBLR\ is given by: 
\begin{equation}
R_{\rm BLR} = a_1 L_{5100}^\beta + a_2 (L_{5100}/M_{BH})^\delta
\label{new_RBLR}
\end{equation}
where \Lopt\ is in units of $10^{44}$\,\ergs, and $a_1$ and $a_2$ are unknown constants.
The BH mass is obtained by multiplying equation 3 by $f_{FWHM}{FWHM}^2/G$, where ${FWHM}$ is in km/sec, 
and $f_{FWHM}/G$ has been absorbed by the other constants. The final expression contains \MBH\ on both sides of 
the equation, and its solution is given by the positive root of the quadratic equation,  with $\delta=1$:
\begin{equation}
M_{BH}=\frac{1}{2} a_1 L_{5100}^{\beta} FWHM^2
       \left[ 1 + \sqrt (1+ \frac{4 a_2 L_{5100}^{1-2 \beta}}{a_1^2 FWHM^2} ) \right ] \,\, .
\label{new_mbh}
\end{equation}
The choice of $\beta$ and $\delta$ is based on the observed R-- L relationships and the single-mass slopes shown in Figure 2. Given the WW2024 and \cite{Bentz2013} results, I tested three values of $\beta$, 0.4, 0.5 and 0.6, and $\delta=1$. As shown below, the exact values are not very important since the 
selection of $a_1$ and $a_2$ compensates for any deviation.

Equation~\ref {new_mbh} has several interesting limits. If the expression under the square root is much greater than unity, and so is the expression in squared brackets, the BH mass becomes
\begin{equation}
M_{BH}= (a_2 L_{5100} )^{0.5} FWHM \,\, .
\label{(limiting_mbh}
\end{equation}
This can be interpreted as $R_{BLR} \propto L_{5100}^{1/2}/ FWHM$. A similar behavior appears in the second term on the right-hand side of equation~\ref{new_RBLR} if the fraction is much larger than 1. 
In such cases,
\Qion$\propto L_{5100}/FWHM^{2}$ or, numerically, for $\eta=0.104$,
$\log Q \approx 1.01 \log (L_{5100}/FWHM^2) + 17.8$, where FWHM is in km/sec.
Since \Qion$\propto$\RBLR$^2$, this can be a direct way to calculate \RBLR\ from two observables, \Lopt\ and FWHM, but only if \RBLR\ in equation~3 is dominated by the second term on the right.  

In section~4 below, I show that the sum of the two terms in equation~3 gives \RBLR$\propto$\Lopt$^{\gamma}$, where $\gamma \approx 0.5$. The reason is not that 
$U \propto$ \Lopt/\RBLR$^2$, but the addition of the term \Lopt/\MBH\ that depends, almost exactly, on \Lopt$^{0.5}$.

To find $a_1$ and $a_2$, one starts by guessing their initial values, and follows a procedure similar to the one described for the single-term method: calculate a series of disk models with a range of \MBH, \LLedd\ and spin, create a sample (or one realization) by stepping over all masses and values of \LLedd, each with a different random inclination, calculate \Lopt(i) and FWHM(i) for each object, and obtain \MBH(i) using equation~\ref{new_mbh}. The final step is to calculate the mean \MBH$(i)-$\MBH$(i=60^\circ)$ for this sample. Then I adjust $a_1$ and $a_2$ in small increments and proceed to the next realization.   $a_1$ and $a_2$ are varied in small linear steps: the first in the range 0.1-10, and the second in the range $3\times 10^7-10^9$.

The entire process requires several hundred realizations, and the final sample contains about 30 pairs of $a_1$ and $a_2$ with a
scatter (standard deviation) in $\log$\MBH\ and $\log$\RBLR\ of 0.26 or less. Next I derive the mean $a_1$ and $a_2$, and repeat the process about 50 more times with this pair of constants. The result is the final scatter for this group of BH masses, \LLedd, and spin.\footnote{Note that repeating a certain realization does not provide exactly the same list of \MBH$(i)$, because of the random inclinations.} 
The typical final
scatter is about 0.22-0.25 dex in BH Mass, and a slightly larger scatter in \RBLR. For comparison, the scatter in BH mass for the single-term method and the same collection of disk models is about 0.35 dex. 
In reality, the values of $a_1$ and $a_2$ are insensitive
to the BH mass in the range $\log M_{BH}=7-9$ and sensitive to the BH spin.

Table 1 lists recommended values for several mass-spin combinations. The listed $a_1$ and $a_2$ pertain to \Lopt. The dispersion in the two constants, as obtained by running exactly the same procedure many times, each with a different combination of randomly selected disk orientations, is typically 10\%\ or less, with the corresponding range of reduced $\chi^2$ 0.6-1.6.  Since real AGN samples contain a range of BH spins, it is recommended to take the average of two or three groups of spins,
for example, an equal number of spin 0 and spin 0.7 BHs.

Figure.~\ref{figure_4_MBH} shows calculated BH mass histograms based on single-and two-term simulations for three groups of sources with  BH masses  of
$10^7$, $10^8$ and $10^9$ \Msun, \LLedd=0.01-0.4, and $\eta=0.104$. The improvement of the two-term solution over the single-term \MBH\ approximation is evident. The histograms are not symmetrical around the best value of \MBH. This is due to the differences, noted earlier, between \Qion\ and \Lopt\ as \RBLR\ indicators, and because the ratio \Lopt/\MBH\ deviates differently from \Lbol/\MBH\ for large and small masses. 

 Running the simulations with a smaller \MBH\ range yields even lower scatter. Increasing the mass range increases the scatter. In particular, for the largest BHs, it is recommended to use the $\log$\MBH=9-10\Msun\ listed in the table.

\begin{table}
\begin{tabular}{lllcc}
$\log$\MBH\ & $\eta$ & $\beta$& $a_1$ & $a_2$ \\
9 - 10 & 0.104 &   0.5 & 0.96 & $3.9 \times 10^8$ \\
7 - 9 & 0.104 & 0.5 & 2.5 & $2.7 \times 10^8$ \\
7 - 9 & 0.104 & 0.4 & 3.1 & $2.5 \times 10^8$ \\
7 - 9 & 0.104 & 0.6 & 2.1 & $2.8 \times 10^8$ \\
7 - 9 & 0.057 & 0.5 & 1.0 & $2.1 \times 10^8$ \\
7 - 9 & 0.321 & 0.5 &4.0 & $6.4 \times 10^8$ \\
\end{tabular}
\caption{Calculated $a_1$ and $a_2$ for various combinations of mass, spin, and slope $\beta$. To obtain BH mass in units of \Msun, use eqn.~\ref{new_mbh} and the numbers listed here. To obtain \RBLR\  in cm, use eqn.~\ref{new_RBLR} and multiply $a_1$ and $a_2$ by $10^{16.123}$.}
\end{table}

\section{Application to large AGN samples}
I used the earlier simulations to assess the accuracy of the two-term method for three specific masses. Additional tests on real AGN samples that span a wider mass range are required.

I tested the new method by considering four AGN samples with published mass estimates based on two lines and 
two monochromatic luminosities: \hb\ and \Lopt, and \mgii\ and \Luv. The four samples are:

\begin{enumerate}

\item 
        The TN12 sample:
        This sample is based on spectroscopic measurements of about 70,000 type-I AGN at redshifts 0-2, mostly from SDSS-DR7. L(\hb), FWHM(\hb), and \Lopt, have been measured for about 1/3 of the sources
        and L(\mgii), FWHM(\mgii) and \Luv\ for about 60\% of the sources. Both line and continuum measurements are available for about 10\%\ of the sources and were used to check the consistency of the mass calculations and the 
 slight differences in FWHM between the two lines.

        TN12  detailed the fitting of the various lines and continua, the treatment of \feii\ lines that limit the accuracy of the fitting at various wavelengths, 
        the treatment of the diffuse continuum
        emission at around 3000\AA, and more. This careful treatment, and the somewhat larger luminosity and mass ranges, are why I prefer this sample over the (larger but otherwise similar) \cite{Wu2022} sample.  Here, I focus on \RBLR\ and \MBH\ calculations based on \Luv\ and FWHM(\mgii).
        The best-fit R-L relationship adopted by TN12 is 
        \RBLR$\propto$\Luv$^ {0.62} $ leading to the following mass estimate:
        \begin{equation}
        MBH=5.6\times 10^6 L_{3000}^{0.62} ( \frac{FWHM(MgII)}
        {1000\, km\,sec^{-1} } ) ^2  \,\, M_\odot \,\, ,
                \label{MBH_TN12}
        \end{equation}
        where $L_{3000}$ is in units of $10^{44}$\,\ergs.
        \item
                The $z \approx 4.8$ T11 sample of \cite{Trakhtenbrot2011}. 
                The work is based on Gemini spectroscopy of 41 high-redshift AGN with accurately measured \mgii\ and \Luv. Most objects have very large BH masses, $\sim 10^9$\Msun\ and even larger. 
                The R-L relationship has a slope which is very similar to the one used later by TN12, but the conversion to BH is made with a constant which is 1.75 times smaller than the one used
                in eqn.~\ref{MBH_TN12}. 

        \item
                The T17 sample \citep[][]{Trakhtenbrot2017}.
                This paper includes 20 $z>5$ AGN that were considered in 2017 to host the largest known BHs. The paper provides spectroscopic references, and \MBH\ is based on FWHM(\mgii), \Luv, and eqn.~\ref{MBH_TN12}.
        \item
                The 2026 most massive active BHs: This sample comprises 19 high-redshift AGN with the largest known active BHs at the time. Three of the objects also appear in T17. The measurements of 
                FWHM(\mgii) and \Luv\ are taken from  
                \cite{Onken2020,Wu2015,Wang2015,Zou2015,Lai2024,Schindler2020,Jiang2024,Mazzucchelli2023,Wolf2024}. Some authors measured the numbers several times, with minor differences between results. This required
                slight modification to put all numbers on the same scale as eqn.~\ref{MBH_TN12}.

        \end{enumerate}

\begin{figure} \centering      
\includegraphics[width=0.95\linewidth]
{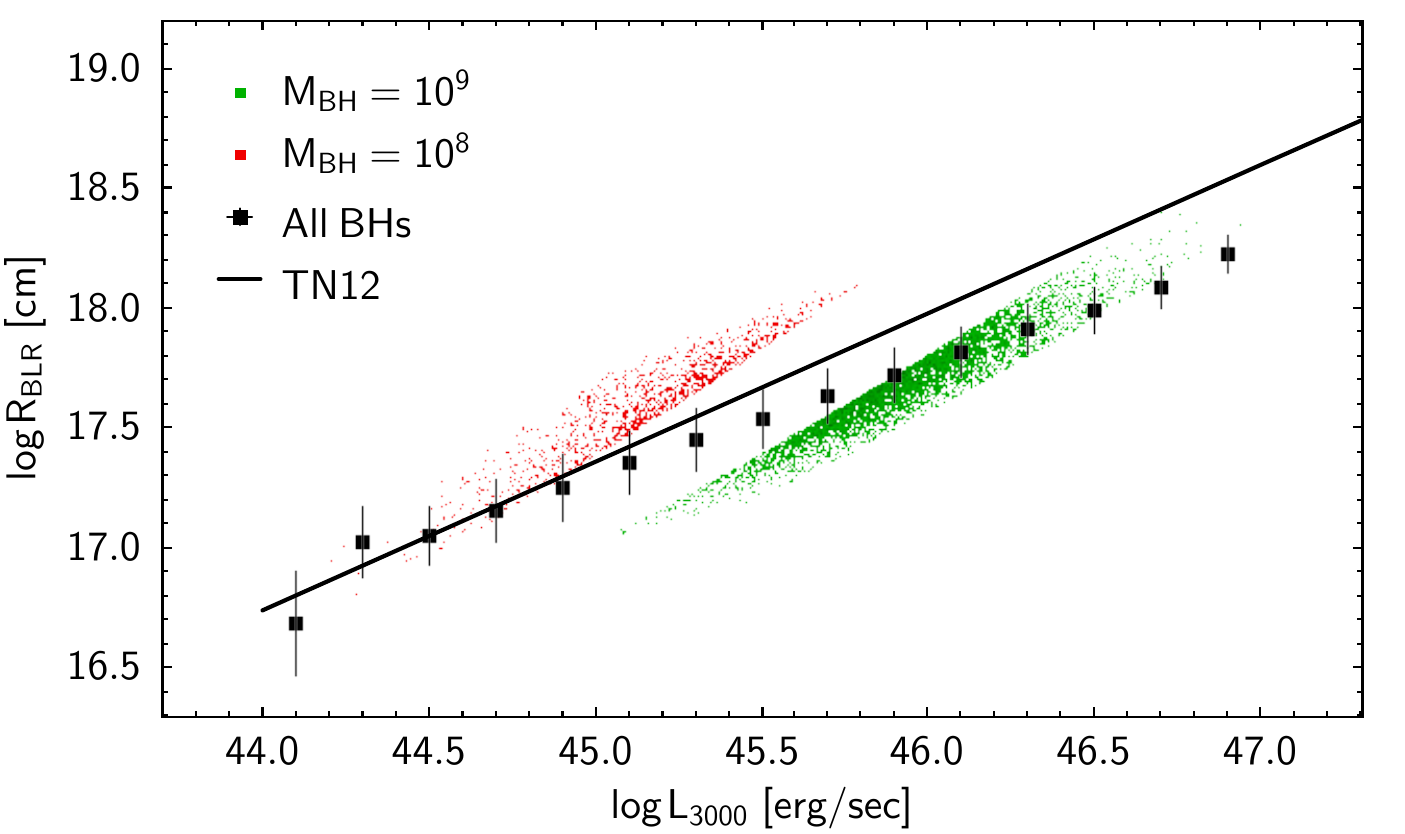}
                \caption{Binned \RBLR\ vs. \Luv\ curve representing all masses in the TN12 sample, assuming a disk with $\eta=0.104$, $a_1=2.5$ and $a_2=2.7\times 10^8$. 
                I show the calculated \RBLR\ for two mass groups with \MBH=$10^8$ and $10^9$\Msun\ in different colors.
                The best curve obtained in TN12 (equation~7) is also shown as a straight line with a slope of 0.62. This line completely misses the mass of the most massive BHs in the sample.   
                }
                 \label{RBLR_vs_L3000}
        \end{figure}

A plot of $\log$\RBLR\ vs. $\log$\Luv\ based on equation~7 in the TN12 sample is shown in Figure~\ref{RBLR_vs_L3000}. Here I  used $\eta=0.104$, $\beta=0.5$, $a_1=2.5$ and $a_2=2.7\times 10^8$. {\it Note again that 
the two-term \RBLR\ is obtained from converting \Luv\ to \Lopt\ assuming the two differ by 0.25 dex and using the constants in Table~1}. 
The sample contains about 47,000 AGN with reliable measurements of \Luv\ and FWHM(\mgii).
The single-term fit from TN12 is shown as a straight line with slope 0.62. The two-term fit for the entire sample is shown across 15 binned \Luv\ groups, with the scatter for each bin. Fitting it by a single line gives 
\begin{equation}
\log R_{BLR} =0.48 \log L_{3000} -4.29 \,\, [cm] \,\, .
\end{equation}
The slope and normalization of this fit differ significantly from those of the single-term fit shown in the diagram. However, a direct comparison with the published TN12 slope is not very meaningful, since the binned curve represents a changing slope rather than a straight line.
I do not show the WW2024 fit with a shallower slope of 0.42 because this curve is normalized to \Lopt\ for AGN with BH masses below the lower limit of the TN12 sample.

\begin{figure} \centering      
\includegraphics[width=0.95\linewidth]
{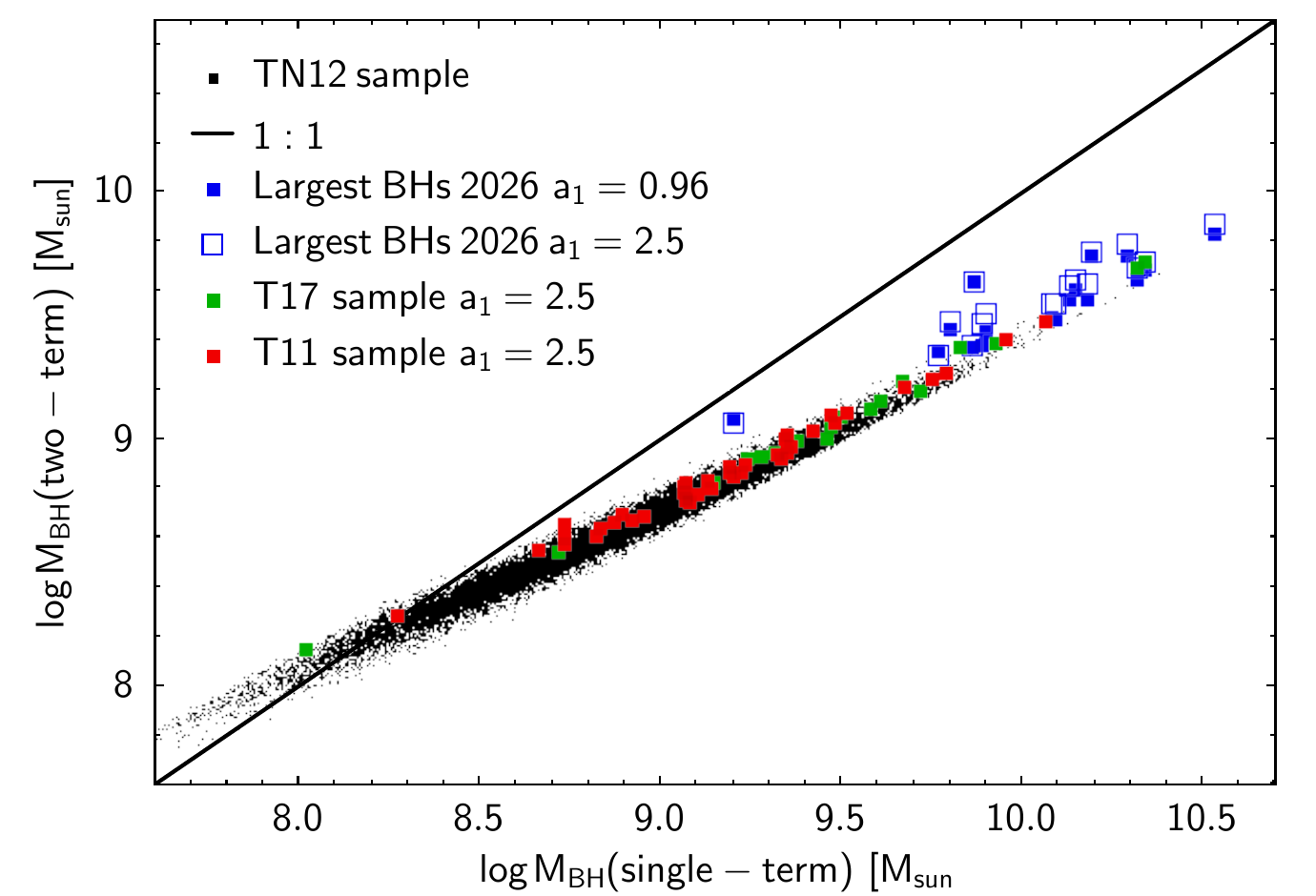}
\caption{Observed vs. calculated BH mass in four \mgii\ samples: T11, TN12, T2017 and the 2026 large BH sample. The calculated masses assume $\eta=0.104$ and the symbol $a_1$ is listed to indicate which entry in Table~1 was used in the calculations. Other spin parameters are shown in the appendix. 
}
\label{MBH_most_massive_BHs}
\end{figure}

Finally, Figure~\ref{MBH_most_massive_BHs} compares the single- vs. two-term methods to calculate \MBH\ as applied to the four samples considered here. I used $\beta$, $\eta$, $a_1$, and $a_2$ as in Figure~4, and for the largest BH mass group I also show the case with $a_1=0.96$, which is better suited for the most massive BHs (see figure caption). 
The figure also shows a 1:1 line, which emphasizes the difference between the two approximations as a function of BH mass. Near \MBH$\approx 10^{10}$\Msun, the difference is about 
0.6 dex.  In particular, \MBH(two-term) never exceeds $10^{10}$ \Msun, while the single-term solution suggests 12 such objects, including four with \MBH(\mgii)$ \ge 2\times 10^{10}$\Msun. All differences trace back to the large discrepancies in \RBLR\ shown in Fig.~\ref{RBLR_vs_L3000}. 
%
Examples for two other BH spins, with $\eta=0.057$ and $\eta=0.321$, are shown in the appendix.

\section{Discussion}

\subsection{Various accretion disks and general AGN models}
This paper aims to improve the measurements of BH mass and BLR size for large samples of type-I AGN. The results depend on the SED of the central accretion disk and on BLR geometry and physics.

Accretion disk properties depend on the disk geometry and the X-ray-producing hot corona.
The simplest case is an optically thick, geometrically thin disk. In this case, SED calculations are simplest, and Comptonization in the disk atmosphere and relativistic corrections at the surface of the disk are easy to implement. The ionizing photon emission rate depends on the Eddington ratio and the spin parameter.
In this work, I do not consider other GR corrections that require ray tracing from the disk to the observer, and reheating of the surface of the disk by returning radiation \citep[e.g.,][]{Laor1990}.

The second case is a slim disk, thought to result from a high inflow rate with \LLedd$\ge 0.4-0.8$. The special geometry of such a disk can shadow much of the surrounding gas and result in significantly smaller \RBLR. Such disks are not considered in this work. The third case is an 'optical-X-ray disk', a combination of a geometrically thin disk and a hot, extended corona. This model has several degrees of freedom, including the fraction of ionizing photons scattered by the corona. The variety of SEDs emitted by such disks is shown by \cite{Wu2025}. In Section\,3 of this paper, I show that despite differences between the SEDs of optical and optical-X-ray disks, the difference in \Qion\ is small and does not affect the main results.

The second consideration is the effect of the ionizing photon flux on the gas in the BLR. Modeling this requires sophisticated photoionization models that were briefly addressed in section~\ref{theoretical_and_empirical}. Three observables can be used to confirm or disprove such models: line intensity, which indicates the mean level of ionization of the gas and the importance of gas density and line optical depth; line EW, which is used to obtain the covering factor of the emitting gas; and line variability, which provides the mean emissivity radius of variable lines. The combination of observed line ratios and line variations shows that the mean covering factor is distance-dependent and cannot be obtained from first principles, such as the assumption of pure recombination.
The new method for measuring \RBLR\ and \MBH\ proposed in this paper is consistent with the RPC cloud model, where the gas density adjusts itself to the flux of ionizing photons, \Qion/$R_{H \beta}^2$.

The recent paper by \cite{Wu2025} addresses some of the issues discussed in the present paper. These authors used the $qsosed$ code to construct SEDs of optical-X-ray disks and to calculate their ionizing photon flux and the resulting line emissivities, at various parts of the BLR. For this, they used either constant-density clouds or a full LOC model. Their Figures~5 and~13 resemble Figure~4 and Figure~A.2 here. 

However, the two papers differ significantly. In \cite{Wu2025}, the number of ionizing photons and \LLedd\ are calculated assuming a constant bolometric correction factor applied to \Lopt, and using several observed line ratios compared with photoionization calculations. Based on such calculations, they show, in their Figure~5, the significant deviation of the calculated \RBLR\ from the \cite{Bentz2013} R-L relation. The two-term method adopted here shows similar deviations in Figure~A.2, without using photoionization calculations or RM lag measurements.   They are therefore more applicable to large AGN samples.

 \cite{Wu2025} could not explain the constant ionization parameter for different AGN, which they found inconsistent with their preferred LOC model. Instead, they proposed a universal hydrogen density law with 
$n_h \approx 10^{12}$ cm$^{-3}$ at \RBLR. Changing this density will change the normalization of \RBLR\ and \MBH. As mentioned above and also noted by \cite{Wu2025}, these difficulties disappear in the RPC model, where the ionization parameter at \RBLR\ is the same in different objects because it scales with \Qion/\RBLR$^2$, and the gas density is determined by the external radiation field \citep[e.g.,][]{Netzer2020}.

\subsection{Advantages and limitations of the new method}

Current estimates of BH mass follow a two-step process: calculate the  BLR size using expressions such as \RBLR(line)$\propto (\lambda L_{\lambda}) ^\beta$, with $\beta=0.4-0.6$, and multiply by $V(line)^2$. A commonly used proxy for the line velocity is FWHM(line), but there are others. The advantage of this approach is the ease of measuring 
$\lambda L_{\lambda}$ and $V(line)$. The weak point is the assumption that 
$\lambda L_{\lambda}$ represents the ionizing luminosity of the source and the ionization parameter in the BLR.  

In this paper, I show that in AGN ionized by a thin accretion disk, with \LLedd\ in the range 0.01\text{--}0.4, and perhaps even all the way to \LLedd=0.8,  the relation between \Qion\ and \Lopt, or \Luv, is far from being a simple multiplication factor, and for a specific BH mass, \RBLR$\propto $\Lopt$^{0.7-0.8}$. This is very far from the standard observed relation given by
\RBLR$\propto $\Lopt$^{0.4-0.5}$, which represents a combination of individual BHs, with the properties of different samples with a wide range of masses (see Figure~2). Not accounting for these properties may lead to inaccurate size estimates and, in turn, incorrect BH mass estimates.
The new method includes two very different terms for estimating \RBLR, better reflecting the constant ionization parameter at the \hb\ producing region. 
The differences between the old and new methods are most noticeable at high BH masses. For 
\MBH$\approx 10^{10}$\,\Msun, they can exceed 0.6 dex.

\subsection{Other methods to estimate \MBH}
There are other ways to estimate \MBH. One is to fit the accretion-disk spectrum directly over a sufficiently wide wavelength range. An example that is not discussed in detail here is \cite{Capellupo2015}, where VLT/$Xshooter$ observations of about 30 sources at $z \approx 1.5$ are fitted with accretion disk spectra at different inclinations.  Most other VLT/$Xshooter$ observations \citep[e.g.,][]{Lai2023,Lai2024} are of high enough quality to measure several broad emission lines, but the spectral coverage is not optimal for fitting the SED. 
There are also more recent JWST-based spectroscopic studies that achieve the wavelength coverage required to define the SED of high-redshift, high-luminosity AGN 
\citep{Trefoloni2025c}. Some of these papers have been criticized on the grounds that they do not include proper ray tracing, which is especially important in high-spin BHs \citep[e.g.,][]{Hagen2023}. I defer a discussion of this issue to a forthcoming publication.

The most reliable current method is K-band interferometry by VLT/GRAVITY, which directly connects the velocity of the gas to the distance from the BH, and to the inclination to the line of sight
\citep[e.g.][and references therein]{GRAVITY2021,GRAVITY2026}. Observations of very luminous high-redshift AGN using this technique are only just beginning and are likely to change the BH mass measurements in large AGN samples. They will likely be the best way to determine whether the new method presented here is, indeed, an improvement over the older RM methods used in earlier publications.    

\section{Conclusions}

This paper investigates a method proposed by NM2010 to estimate \RBLR\ using a two-term expression. This is motivated by the assumption that the BLR gas is ionized by the SED of a thin accretion disk and that in such systems there is a simple connection between the BH mass, BH spin, BH accretion rate, and the ionizing luminosity emitted by the disk.  The main findings are:
\begin{enumerate}
    \item 
Estimating the mean emissivity distance of \hb\ and similar lines in large AGN samples, based on the extrapolation of direct RM-based measurements of low-luminosity small-BH mass sources, can result in an incorrect \RBLR\ due to the fact that \Lopt\ and \Luv\ are not reliable proxies of the number of ionizing photons and do not provide the correct ionization parameter. 
\item 
There is a simple way to add a new term proportional to \Lopt/\MBH\ to the commonly used approximation of \RBLR. The resulting two-term expression provides an improved estimate of \Qion\ and the ionization parameter at the maximum emissivity of the \hb\ line.
\item 
The two-term expression yields a quadratic equation for \MBH. Solving it requires two new constants, which are also used in the revised \RBLR\ approximation. This paper provides the recommended constants.
\item 
The two-term approximation consistently yields a smaller \RBLR\ and BH mass for \MBH$\ge 10^8$\Msun. For the largest known BHs,  \MBH\ is about a factor of four lower than the older estimates based on the observed \Lopt\ and \Luv.
\end{enumerate}

\section*{Acknowledgements}

I am grateful to Shai Kaspi for his comments. The anonymous referee's comments and suggestions helped improve this paper considerably. 

This paper is dedicated to the memory of my colleague and good friend, Brad Peterson. Brad was one of the initiators and leading figures of a new field devoted to measuring black-hole masses and broad-line region sizes in AGN. I worked with him on many projects, both small and large, since 1990, and learned a great deal from his meticulous treatment of astronomical data as well as from his remarkable ability to conceive and organize major projects and to bring outstanding scientists into them. Brad passed away on 2 April 2026, while I was working on the final version of this paper.

\section*{Data Availability}
All data used in this paper were obtained from published AGN samples. References are given in the text.

\bibliographystyle{mnras}
\bibliography{all_references_aug26}


\appendix

\section{Dependencies on BH mass and spin parameter}
\begin{figure} \centering      
\includegraphics[width=0.95\linewidth]{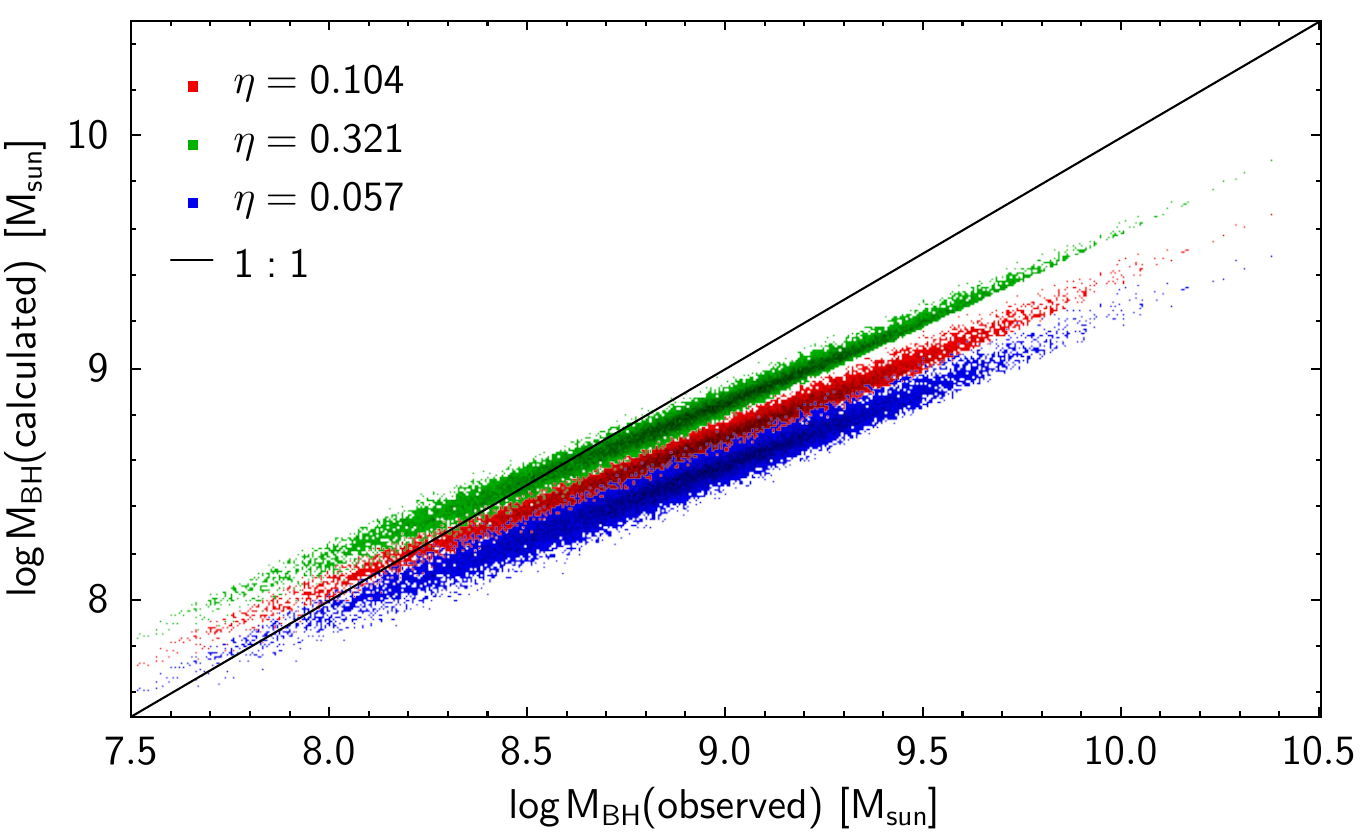}
\caption{The dependence of calculated mass in the TN12 sample on spin parameter.
}
\label{MBH_additional_spins}
\end{figure}

The revised \MBH\ mass estimates shown in Fig.~\ref{MBH_most_massive_BHs}
were calculated for a spin parameter of 0.7 and $\eta=0.104$. Fig.~\ref{MBH_additional_spins} shows the equivalent cases of $\eta=0.057$ and $\eta=0.321$. The best agreement with the TN12 estimates is for cases with very high spin. The maximum deviations from the 1:1 curve are for $\eta=0.057$.

\begin{figure} \centering      
\includegraphics[width=0.95\linewidth]{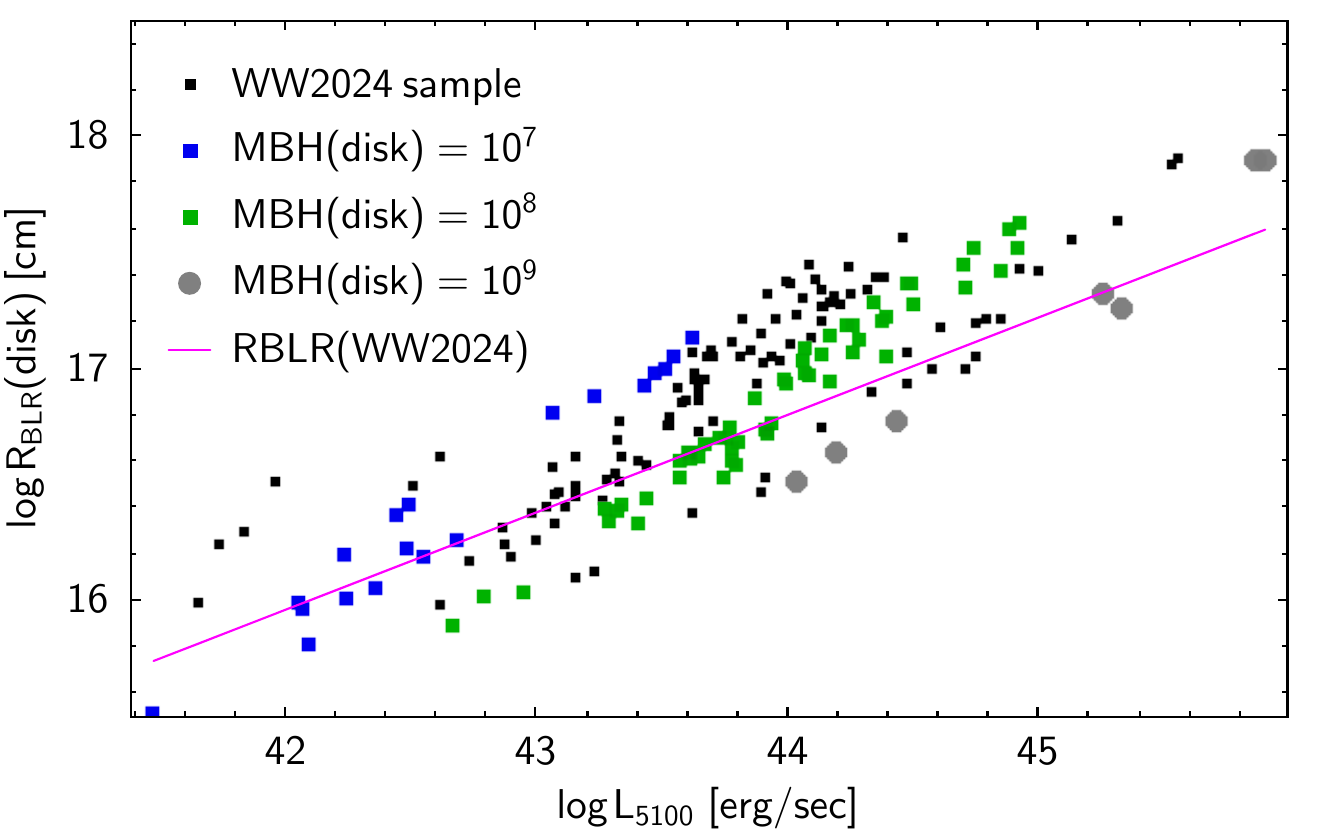}
\caption{Three BH mass groups in the WW2024 sample calculated with equation 3, assuming $\eta=0.104$. The mass range in each group is 0.5 dex. 
}
\label{RBLR_disk_WW2024}
\end{figure}

Figure~\ref{RBLR_disk_WW2024} shows \RBLR\ calculated for the WW2024 sample using equation 3. Note that the slopes of the various BH mass groups are much steeper than $\beta=0.42$, but the combined sample slope is close to $\beta=0.5$. 

\section{\LLedd\ distributions for the single-term and two-term methods}
 The \cite{Risaliti2026} paper on the distribution of \LLedd\ in the SDSS sample has been addressed in section 3.2.2. These authors combined virial-based BH mass measurements with new ways to estimate \Lbol\ and found a narrow \LLedd\ distribution centered near 0.1. 
I tested this idea on the TN12 sample by calculating BH masses and \LLedd\ in the two ways compared in this paper, and by computing  \Lbol\ using measured \Luv\  in TN12, along with the bolometric correction factors from \cite{Netzer2019}.  These factors reproduce accretion-disk SEDs over a wide mass and luminosity range and carry significant uncertainty, on the order of 0.3 dex.

\begin{figure} \centering      
\includegraphics[width=0.95\linewidth]{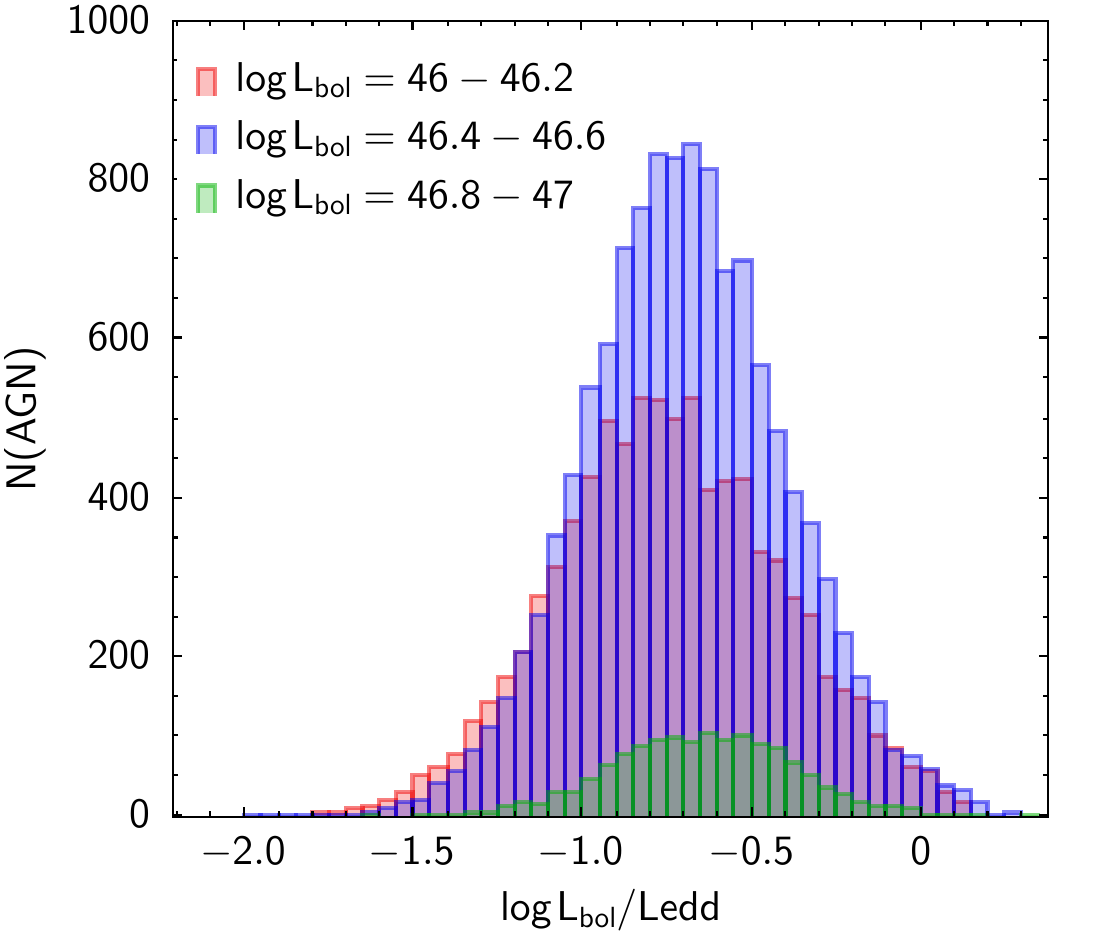}
\caption{$\log$\LLedd\ distributions in three luminosity bins of the TN12 sample using
the single-term method to calculate \MBH. The three are centered at \LLedd=0.2, with only a slight shift to larger values that depends on \Lbol.  
}
\label{Ledd_TN12_old}
\end{figure}

\begin{figure} \centering      
\includegraphics[width=0.95\linewidth]{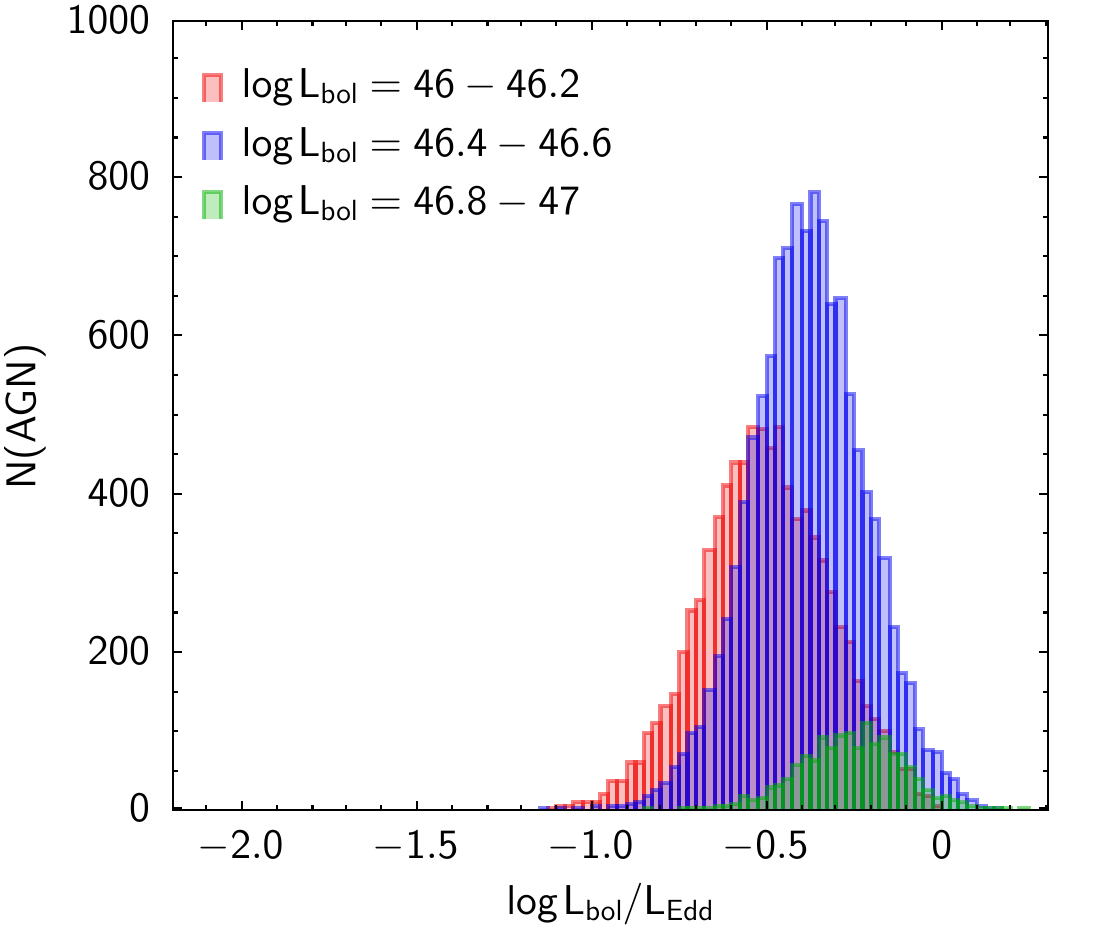}
\caption{As in Figure~\ref{Ledd_TN12_old} but using the two-term method for calculating \MBH. \LLedd\ has smaller dispersion and shifts to larger values because the method systematically yields smaller masses. 
}
\label{Ledd_TN12_new}
\end{figure}

The results $\log$\LLedd\ for three luminosity groups are shown in Figures~\ref{Ledd_TN12_old} and ~\ref{Ledd_TN12_new}.
The \LLedd\ shown in Figure~\ref {Ledd_TN12_old} is based on the single-term mass-estimate method. It is centered around 0.2, with a slight tendency for more massive sources to have a slightly larger \LLedd. The differences from the \cite{Risaliti2026} results stem from differences in estimating \Luv\ and $k_{BOL}(3000)$.
The two-term method shown in Figure~\ref{Ledd_TN12_new} yields markedly different $\log$\LLedd\ distributions due to the smaller BH masses.
\LLedd\ increases with \Lbol, and its dispersion is significantly smaller. 
Some of these sources are among the most luminous AGN known, with \LLedd\ exceeding the more conservative limit studied in this paper (0.4). This may well be a real effect, as indicated, for example, in several studies of such extreme cases \cite[e.g.,][and references therein]{GRAVITY2026}.                                                             

\bsp	
\label{lastpage}
\end{document}